%% file: main.tex
\documentclass[aps,prl,reprint,longbibliography,superscriptaddress,nofootinbib]{revtex4-2}

\usepackage{amsmath}
\usepackage{amsthm}
\usepackage{amssymb}
\usepackage{graphicx}
\usepackage{booktabs}
\usepackage{color}
\usepackage{xspace}
\usepackage{braket}
\usepackage{dsfont}
\usepackage{slashed}
\usepackage{array}
\usepackage[math]{cellspace}
\usepackage{enumitem}
\usepackage{hyperref}

\graphicspath{{figures/}{diagrams/}}
\makeatletter
\g@addto@macro\bfseries{\boldmath}
\makeatother

\NewDocumentCommand{\tr}{t\left}{%
    \mathop{\mathrm{tr}}\nolimits\IfBooleanT{#1}{\!\left}}

\newcommand{\PETaff}{Peterhouse, Trumpington Street, Cambridge CB2 1RD, UK}
\newcommand{\CAVaff}{Cavendish Laboratory, University of Cambridge, Cambridge CB3 0HE, UK}

\begin{document}

\title{Per-event quantum state tomography at particle colliders}

\author{Rados\l{}aw P. Grabarczyk}
\affiliation{\PETaff}
\affiliation{\CAVaff}

\author{Christopher G. Lester}
\affiliation{\PETaff}
\affiliation{\CAVaff}

\date{\today}

\begin{abstract}
    We introduce a new method for inferring the spin-density matrix of a set of decaying particles produced at particle colliders without binning production kinematics. The method allows for a per-event spin-density matrix extraction from data with fiducial cuts and detection inefficiencies. Using a neural-network-based approach, we introduce a loss function capable of fitting the spin-density matrix directly from the sample at hand without the need for calibration curves or extrapolation to full phase space. The method is based on previous work of one of the authors on finding broken symmetries in collider data; in our case, the relevant symmetry consists of spatial rotations in the parent particle's rest frame. We demonstrate our method on simulated $pp \rightarrow Z jj$ and dileptonic $pp\rightarrow t\bar{t}$ events. In both cases, a single fit permits changes of spin basis and the extraction of linear and nonlinear spin observables without retraining.
\end{abstract}

\maketitle

Particle colliders allow the production and study of particles that decay after traveling only microscopic distances. Short-lived particle properties are commonly inferred from the distribution of their decay products; one may measure the particle's quantum numbers that classify its total spin, mass, parity, and charge. Beyond these, the determination of the quantum spin state in which they are produced in a scattering event of interest has gained significant attention in recent years~\cite{review, BarrTomography, DensityMatrixNiftyTool, NLOTomography, NLOTomography2, ManchesterTomographyEFT, BayesianDensity, SMEFTPellicoli, NLOTomography3}.

The quantum spin state of a set of particles is generally described by the spin-density matrix (SDM) $\rho$, which encodes a statistical mixture of quantum states. It is a complex Hermitian positive semidefinite (PSD) matrix of unit trace. With the SDM, the expectation value of any quantum mechanical operator acting on the system at hand can be evaluated using the Born rule
\begin{equation}
    \label{eq:Born-rule}
    \langle \hat{O}\rangle = \tr(\rho \hat{O}).
\end{equation}
Let us first consider a single particle. Denote the direction of motion of the decay product acting as the \textit{spin-analyzer} in the parent particle's rest frame by $\hat{q}$. In terms of the parent particle's SDM, the probability of observing $\hat{q}$ is given by
\begin{equation}
    \label{eq:single-particle-POVM}
    p(\hat{q}) = \tr\left(\rho \Gamma_{\hat{q}}\right),
\end{equation}
where $\Gamma_{\hat{q}}$ will be referred to as the \textit{decay matrix} in this Letter. For example, in a leptonic top-quark decay, when the lepton acts as the spin analyzer, at leading order one has $\Gamma_{\hat{q}} = (\mathds{1}_2 + \hat{q} \cdot \vec{\sigma})/4\pi$, where $\vec{\sigma}$ denotes the vector of Pauli matrices. The inference of $\rho$ from relations such as the one in Equation~\eqref{eq:single-particle-POVM} is called \textit{quantum state tomography}.

In the presence of fiducial cuts on final-state particles and a varying efficiency of detection dependent on the particle's kinematics, $p(\hat{q})$ is instead described by
\begin{equation}
    \label{eq:decay-distribution-realistic}
    p(\hat{q}) = \frac{\int\!\mathrm{d}\mu(\Phi) \tr(\rho(\Phi) \Gamma_{\hat{q}}) \varepsilon(\Phi, \hat{q}) f(\Phi, \hat{q})}{\mathcal{N}(\rho)},
\end{equation}
where $\Phi$ denotes parent-particle kinematic variables, $\varepsilon(\Phi, \hat{q})$ denotes the efficiency of detecting the event, and $f(\Phi, \hat{q})$ encodes detector acceptance --- it is equal to 1 if the event passes fiducial cuts and 0 otherwise. Here, $\mathrm{d}\mu(\Phi)$ denotes the probability measure over production kinematics before event selection. $\mathcal{N}(\rho)$ is a normalization factor and $\rho(\Phi)$ describes the SDM for a particular production configuration. At the level of our analysis, the event can be described by the set $\{\Phi, \hat{q}\}$, as long as $\Phi$ contains all parent-particle kinematic variables that influence the direction of spin analyzers in the lab frame, and contains only variables that remain fixed when the decay is rotated in the parent rest frame. Otherwise, $\Phi$ is unconstrained and can contain any further information about the event. For multibody decays, we assume that the spin dependence of the decay is captured by $\hat{q}$. For brevity, we omit the dependence of $\varepsilon$ and $f$ on the remaining decay-product momenta.
    
The presence of $\varepsilon(\Phi, \hat{q})$ and $f(\Phi,\hat{q})$ in Equation~\eqref{eq:decay-distribution-realistic} complicates quantum state tomography in particle colliders. Previous analyses have performed likelihood fits to decay angle distributions with the help of a full detector simulation~\cite{ZBosonATLASAngular, CMSttbarSDM} or have used calibration curves for a single observable of interest~\cite{ATLASttbar} in order to extrapolate from a distribution with detector effects (Equation~\eqref{eq:decay-distribution-realistic}) to an inclusive distribution without them (Equation~\eqref{eq:single-particle-POVM}). All methods proposed to date require a binning in $\Phi$ to quantify efficiency and acceptance effects in different phase-space regions. When $\Phi$ contains many variables, such methods can suffer the curse of dimensionality.

In this Letter, we propose a method in which a neural-network-based approximation of $\rho(\Phi)$ is directly recovered from data using self-supervised learning. Our method can handle efficiency and acceptance effects, but cannot handle smearing; it is meant to be used either in regimes where smearing is negligible (this can be true for decays into soft leptons with well-reconstructed tracks~\cite{LHCb1, LHCb2}), or on the outputs of an unbinned unfolding procedure, such as OmniFold~\cite{Omnifold}.

We name the method ``which is real'' tomography as it is a direct application of the ``which is real'' philosophy of searching for broken symmetries in collider data~\cite{LesterTombs}. In this case, the broken symmetry is the $\mathrm{SO}(3)$ group of spatial rotations in the rest frame of each parent particle of interest.

The SDM is represented using a deep neural network (DNN). The input to the DNN is the set of relevant production-level kinematic variables, $\Phi$. 

Let the target SDM be $\rho(\Phi) \in \mathbb{C}^{n{\times}n}$. Then, the final layer of the DNN outputs a complex matrix $L(\Phi) \in \mathbb{C}^{n{\times}n}$ and associates it to a physical SDM via
\begin{equation}
    \label{eq:cholesky}
    \rho_{\mathrm{NN}}(\Phi) = \frac{L(\Phi)^{\dagger}L(\Phi)}{\tr(L(\Phi)^{\dagger}L(\Phi))}.
\end{equation}
This parameterization of $\rho$ is Hermitian, PSD and has unit trace. The choice of $L$ being an unconstrained complex matrix introduces a redundancy beyond scale invariance: $\rho$ is invariant under the transformation $L \rightarrow U L$, where $U$ is an $n{\times}n$ unitary matrix. We find that this additional flexibility reduces the dependence of the learned SDM on random neural network initializations and thus stabilizes the method. In the case when only the real part of the SDM can be recovered, we use $L \in \mathbb{R}^{n{\times}n}$ instead.

At each training epoch, for each real event, we construct a fake event. The decay direction of the spin analyzer is sampled uniformly on the sphere in the rest frame of the parent particle; all other event properties are fixed. All other decay products of the particle of interest are rotated rigidly, together with the spin analyzer. Next, efficiency factors and acceptance cuts are \textit{reapplied}. If the fake event does not pass acceptance cuts, it is regenerated until one is accepted. Here, we apply efficiency factors as weights in the loss function, equal to $\varepsilon(\Phi, \hat{q}')$. Such continuous parameterizations of efficiency factors can be obtained using divergence-based methods described in Ref.~\cite{JeremysThesis}.

The joint distribution of decay directions $\hat{q}$, $\hat{q}'$ and production kinematics $\Phi$ in paired real-fake events weighted by the fake-event efficiency factor is
\begin{equation} \label{eq:pairDistribution}
    \begin{aligned}    &p_{\mathrm{joint}}(\hat{q},\hat{q}',\Phi) = \tr\left(\rho(\Phi)\Gamma_{\hat{q}}\right)\\ &\times
        \varepsilon(\Phi,\hat{q})\varepsilon(\Phi,\hat{q}')f(\Phi,\hat{q})
              f(\Phi,\hat{q}') A(\Phi)/\mathcal{\overline{N}}(\rho),
    \end{aligned}
\end{equation}
where $\mathcal{\overline{N}}(\rho)$ is a normalization factor and $A(\Phi) = (\int \mathrm{d}\Omega_{\hat{q}'} f(\Phi, \hat{q}'))^{-1}$ arises from sampling the fake event until it passes fiducial cuts.

\begin{figure}
    \centering
    \includegraphics[width=\columnwidth]{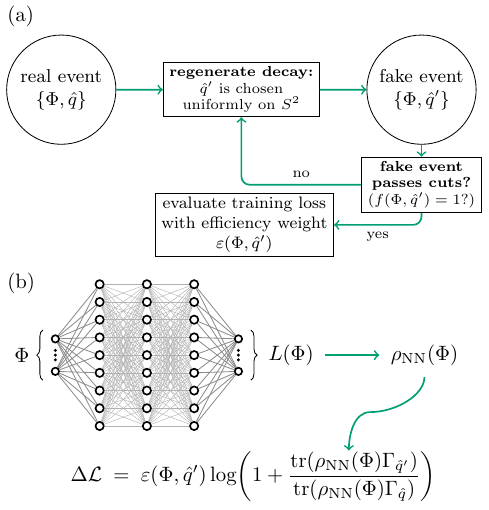}
    \caption{A diagram representing the method described in this Letter applied to a single-particle SDM. (a) The generation of ``fake'' events. (b) Computation of the loss during training. $\rho_{\mathrm{NN}}(\Phi)$ is calculated using Equation~\eqref{eq:cholesky} and the loss function is incremented with the use of appropriate decay matrices.}
    \label{fig:training-scheme}
\end{figure}
During training, we minimize a loss function that in the limit of infinite statistics is represented by the following loss functional~\cite{LesterTombs}
\begin{equation}
    \label{eq:lossFunctional}
    \begin{aligned}
        \mathcal{L}[\rho_{\mathrm{NN}}]
        = \int \!\mathrm{d}\mu(\Phi)\!
           \int\limits_{S^2}&\!\mathrm{d}^2\Omega_{\hat{q}}\! 
           \int\limits_{S^2}\!\mathrm{d}^2\Omega_{\hat{q}'}\,p_{\mathrm{joint}}(\hat{q},\hat{q}',\Phi)\\
        &{\times} 
           \log\left(1 +\frac{\tr\left(\rho_{\mathrm{NN}}(\Phi)\Gamma_{\hat{q}'}\right)}{\tr\left(\rho_{\mathrm{NN}}(\Phi)\Gamma_{\hat{q}}\right)}\right).
    \end{aligned}
\end{equation}
We show in Appendix~\ref{app:derivationoflossminimum} that this functional is minimized when
\begin{align}
    &\frac{\tr\left(\rho_{\mathrm{NN}}(\Phi)\Gamma_{\hat{q}}\right)}
           {\tr\left(\rho_{\mathrm{NN}}(\Phi)\Gamma_{\hat{q}'}\right)}
    =
       \frac{p_{\mathrm{joint}}(\hat{q},\hat{q}',\Phi)}
            {p_{\mathrm{joint}}(\hat{q}',\hat{q},\Phi)}
    =
       \frac{\tr\left(\rho(\Phi)\Gamma_{\hat{q}}\right)}
            {\tr\left(\rho(\Phi)\Gamma_{\hat{q}'}\right)},
    \label{eq:minimiseLoss}
\end{align}
for almost all $(\hat{q},\hat{q}',\Phi)\in\mathrm{supp}(p_{\mathrm{joint}})$, where $\mathrm{supp}(p_{\mathrm{joint}})$ denotes the region in which real-fake events occur in the selected sample.

\begin{figure*}[t]
    \centering
    \includegraphics[width=\textwidth]{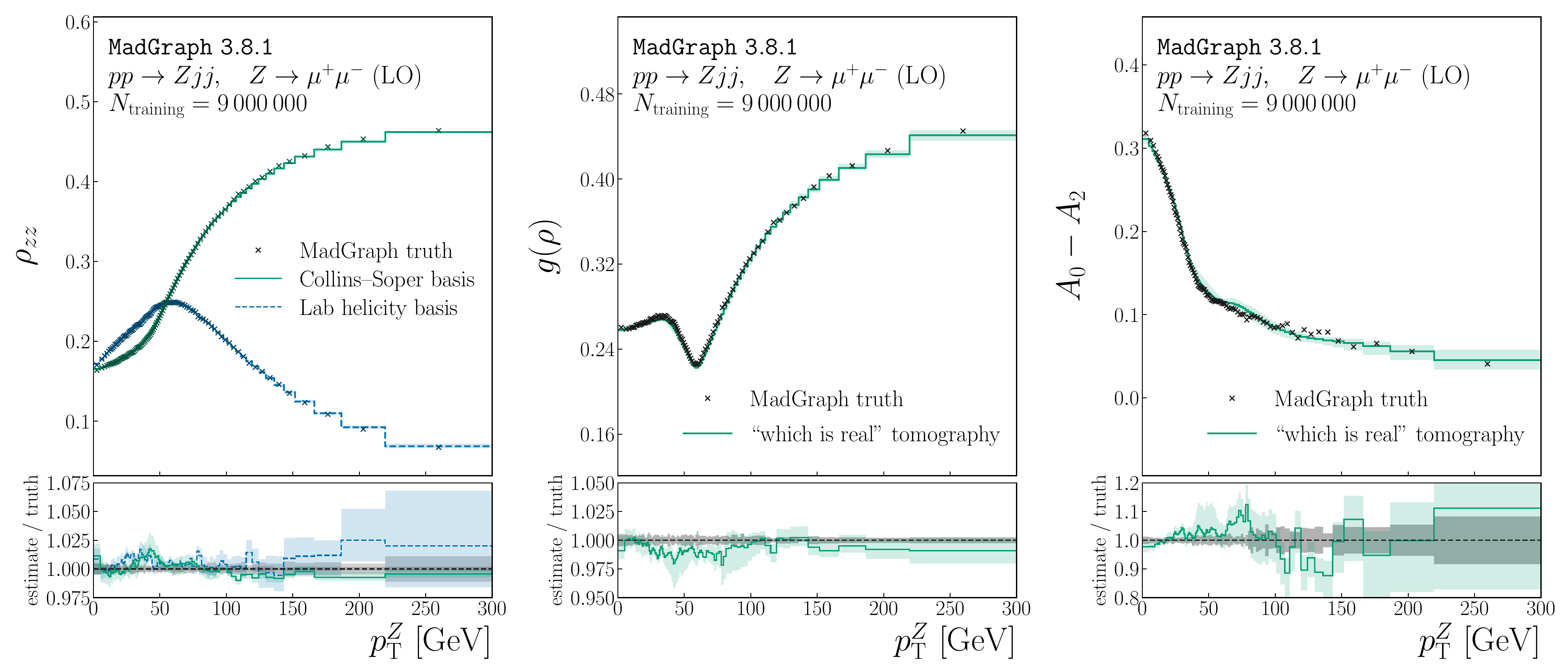}
    \caption{The results of ``which is real'' tomography in $pp \rightarrow Zjj$ events simulated at LO with $\texttt{MadGraph}$. Fit bands span ten random initializations. $\texttt{MadGraph}$ bands show jackknife uncertainties on the bin averages.}
    \label{fig:fLresults}
\end{figure*}

If the decay matrices within the detector acceptance are informationally complete, Equation~\eqref{eq:minimiseLoss} and the unit-trace condition imply that $\rho_{\mathrm{NN}}(\Phi) = \rho(\Phi)$. This is generally the case for particles decaying with parity violation. Without informational completeness, only certain combinations of components of $\rho$ can be determined. For example, in the case of a $J/\psi \rightarrow \mu^{+} \mu^{-}$ decay, where parity is not violated, $\rho_{\mathrm{NN}}$ and $\rho$ are only equivalent at the level of predicted expectation values of squares of spin operators; not at the level of operators linear in spin. It is impossible to recover other parameters of $\rho(\Phi)$ from muon momentum measurements alone in this case.

The single-particle fake-event generation procedure and loss calculation are summarized in Figure~\ref{fig:training-scheme}. The generalization to multiple particles is shown in Appendix~\ref{app:multiparticle}.

In order to conduct a proof-of-principle test of our method with a one-particle state, we generate 10M $pp\rightarrow Zjj$ events at leading order (LO) with \texttt{MadGraph5\_aMC@NLO v3.8.1}~\cite{MadGraph} at $\sqrt{s} = 13$ TeV. $Z$ bosons are produced on-shell and decayed into $\mu^{+}\mu^{-}$ with \texttt{MadSpin}~\cite{MadSpin}; we are interested in learning the $Z$-boson SDM as a function of its kinematics. We use \texttt{MadGraph}-provided per-event production SDMs~\cite{DuruptDensity} to test our fitted $\rho_{\mathrm{NN}}(\Phi)$.

We require the muons to have $p_{\mathrm{T}} > 25$ GeV and $|\eta| < 2.5$ and each of the two leading jets to have $p_{\mathrm{T}} > 20$ GeV and $|\eta| < 5$. The jets must also satisfy $\Delta R(j_1, j_2) > 0.4$, where $\Delta R = \sqrt{\left(\Delta y\right)^2 + \left(\Delta \phi\right)^2}$.

In this study, we neglect the part of the $Z$-boson SDM which requires a nonzero spin-analyzing power; this is equivalent to symmetrizing $p(\hat{q})$ about the origin. The corresponding recoverable components of the $Z$-boson SDM have been shown to be more perturbatively stable~\cite{NLOTomography}. The parity-even decay matrix at leading order in the $m_{\mu}/m_{Z} \rightarrow 0$ limit is
\begin{equation}
    \label{eq:gammaParityEven}
    \Gamma_{\hat{q}}(Z\rightarrow\mu^{+}\mu^{-};\,\mathrm{parity}\,\mathrm{even}) = \frac3{8\pi} \left(\hat{q} \cdot \vec{S}\right)^2
\end{equation}
where $\vec{S}$ is the vector of spin-1 operators. We choose a Hilbert space basis in which spin operators satisfy $(\hat{S}_k)_{mn} = -i \varepsilon_{kmn}$; this corresponds to a basis consisting of linear polarization states along $x$, $y$ and $z$. In this basis, only the real part of the SDM can be recovered with decay matrices shown in Equation~\eqref{eq:gammaParityEven}. We thus make the DNN output 9 real numbers that are reshaped into $L \in \mathbb{R}^{3{\times}3}$. In the parent particle's rest frame, we choose the Collins-Soper (CS) basis ~\cite{CollinsSoper} to define the decay direction.

For the set of production kinematic variables that enter $\Phi$, we choose the $Z$-boson transverse momentum, rapidity and energy. We outline the hyperparameters of the DNN and the preprocessing in the Supplemental Material.

The fit results are shown in Figure~\ref{fig:fLresults}. Because the task is a self-supervised fit with no truth labels in the training, all 10M events can be used for plotting and comparisons to MadGraph truth. When plotting quantities differentially in one variable, other variables in $\Phi$ are integrated out by averaging $\rho_{\mathrm{NN}}(\Phi)$ over all events in the dataset that belong in a given bin of interest. Using the trained network, we compute $\rho_{zz}$ in two different bases. By default, the network provides $\rho_{zz}$ in the CS basis. We also calculate, from the same fit, $\rho_{zz}$ in the lab-helicity basis, which is equivalent to the longitudinal polarization fraction. For each event it is given by $f_{\mathrm{L}} = \hat{z}_{\mathrm{hel}}^T \rho \hat{z}_{\mathrm{hel}}$, where $\hat{z}_{\mathrm{hel}} = -\sin \omega \hat{x}_{\mathrm{CS}} + \cos \omega \hat{z}_{\mathrm{CS}}$ and $\omega = \mathrm{atan2}(p_{\mathrm{T}}, m_{\mu\mu}\tanh(y_Z))$. 

Next, we calculate the quantity 
\begin{equation}
g(\rho) = \max_{\hat{n} \in S^2} \tr(\rho (\hat{n} \cdot S)^2) - \min_{\hat{n} \in S^2} \tr(\rho (\hat{n} \cdot S)^2),
\end{equation}
which is not linear in $\rho$. It is computed per-event for our fitted SDMs, but \texttt{MadGraph} SDMs must be mixed between different production channels and dijet configurations before computation for a fair comparison; this is because in the fit, jet momenta do not enter $\Phi$, and thus the fitted SDM $\rho_{\mathrm{NN}}(\Phi)$ is not conditioned on them. The way the mixing is done in practice is outlined in the Supplemental Material.

\begin{figure*}[t]
    \hsize=\textwidth
    \linewidth=\textwidth
    \columnwidth=\textwidth
    \centering
    \includegraphics[width=\textwidth]{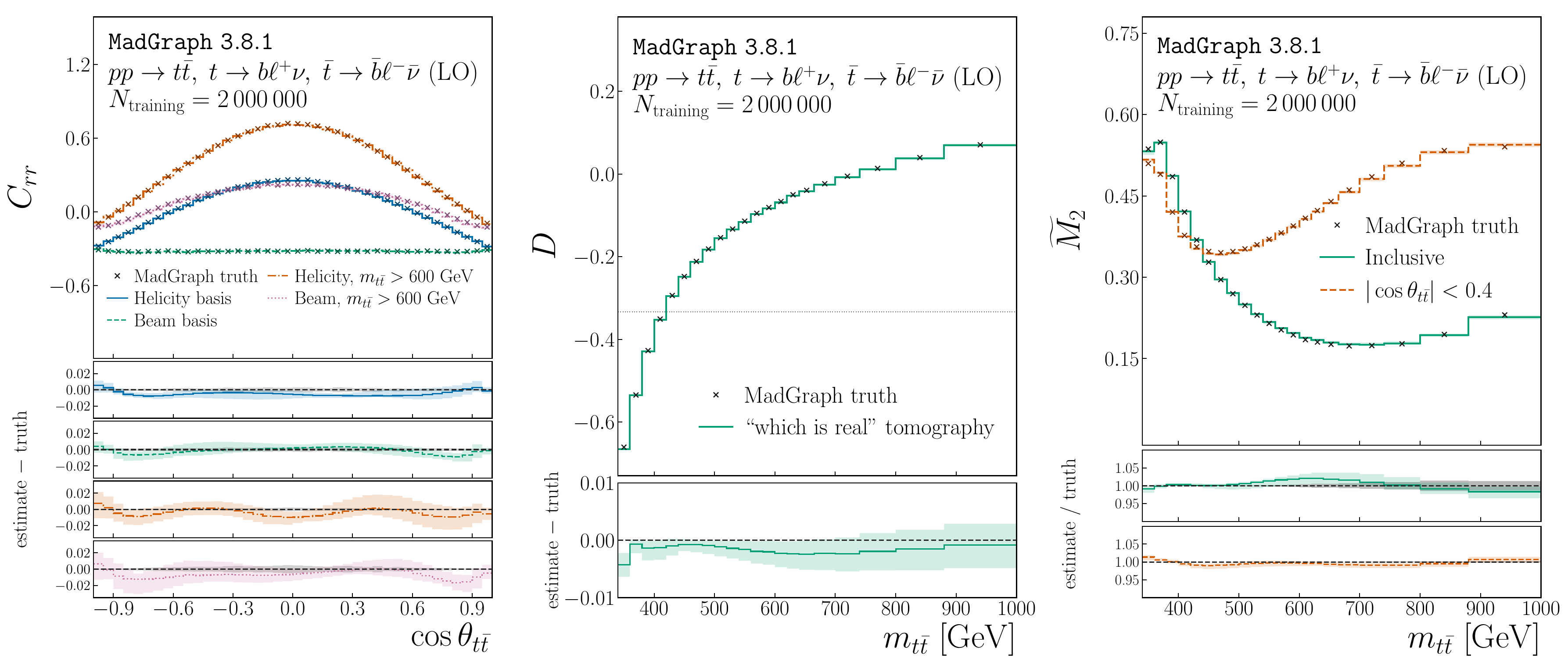}
    \caption{The results of ``which is real'' tomography in dileptonic $pp \rightarrow t\bar{t}$ events simulated at LO with $\texttt{MadGraph}$. Fit bands span ten random initializations. $\texttt{MadGraph}$ bands show jackknife uncertainties on the bin averages. The middle plot can be compared to Figure 2b of Ref.~\cite{ATLASttbar} and the rightmost plot can be compared to the upper two panels of Figure 1 of Ref.~\cite{MagicCMS}. These comparisons are qualitative due to differences in phase-space definitions.}
    \label{fig:ttbarresults}
\end{figure*}

Finally, we show fit results for the difference between two ``angular coefficients''~\cite{ZBosonATLASAngular} 
\begin{equation}
A_0 - A_2 = 2 - 4 \rho_{yy},
\end{equation}
which quantifies the breaking of the Lam-Tung relation ($A_0 = A_2$)~\cite{LamTung} by the presence of two real emissions. This variable shows larger fluctuations of the fit around the truth value. Due to its fluctuations with respect to jet kinematics, it is more challenging to extract $\rho_{yy}$ from data when jet kinematics are marginalized.

We find that the fitted results are compatible with the $\texttt{MadGraph}$ truth for all tested observables in well-represented regions of phase space. The region which is not shown in the plots, $p^{Z}_{\mathrm{T}} > 300$ GeV contains around 0.6\% of events.

Next, we test our method on a bipartite qubit state; we choose $pp \rightarrow t\bar{t}$, where both $t$ and $\bar{t}$ decay leptonically. We simulate this process at LO in \texttt{MadGraph} in order to be able to extract production-level bipartite SDMs. The collision energy is set to $\sqrt{s} = 13$ TeV.

We require the leading lepton to have $p_{\mathrm{T}} > 25$ GeV and the subleading lepton to have $p_{\mathrm{T}} > 10$ GeV. Both $b$ jets are required to satisfy $p_{\mathrm{T}} > 25$ GeV. Both $b$ jets and leptons must be in the $|\eta| < 2.5$ region. Finally, for all lepton-$b$ jet pairs, we require $\Delta R \geq 0.4$. These cuts are analogous to those in the original ATLAS entanglement analysis~\cite{ATLASttbar}.

Our chosen Hilbert space basis consists of eigenvectors of $\sigma_{z}$ with eigenvalues $+1$ and $-1$ respectively. To calculate decay angles, we choose the helicity basis defined in Appendix C of Ref.~\cite{DuruptDensity}. The inputs to the network describe $t\bar{t}$ production kinematics in the lab frame and in the center-of-mass frame of the $t\bar{t}$ system; they are listed together with the DNN hyperparameters in the Supplemental Material. The results of training on 2M events are shown in Figure~\ref{fig:ttbarresults}.

To show the basis flexibility and unbinned nature of our method, we compute $C_{rr} = \tr(\rho (\sigma_y \otimes \sigma_y))$ as a function of the angle between the top quark and the beam in the $t\bar{t}$ center-of-mass frame, $\theta_{t\bar{t}}$. We compute $C_{rr}$ both in the original helicity basis, and in the beam basis, where a kinematics-dependent rotation is applied per-event before mixing SDMs in a given bin. Additionally, we plot this quantity with a $m_{t\bar{t}} > 600$ GeV cut applied \textit{after} the fit in both bases; around 20\% of events pass this cut.

Next, we calculate $D$, the observable used by ATLAS to witness spin entanglement in the $t\bar{t}$ process. In our helicity basis convention, it is defined as
\begin{equation}
D = \frac1{3}\tr(\rho(-\sigma_x \otimes \sigma_x + \sigma_y \otimes \sigma_y - \sigma_z \otimes \sigma_z)).
\end{equation}
A value of $D < -1/3$ signals entanglement. We observe good agreement between the $\texttt{MadGraph}$ truth and our method; this suggests that a good unbinned fit of this observable is achievable with statistics expected in the Run 2 + Run 3 dataset.

Finally, we plot the magic between top quarks, an observable proposed for this process in Ref.~\cite{MagicTopQuarks} and measured by CMS~\cite{MagicCMS}. The fitted- and truth-level SDMs across the sample that belong in each bin are transformed to the alternative helicity basis used by CMS in Ref.~\cite{MagicCMS} (this is indicated by the subscript ``CMS'') and mixed before calculating
\begin{equation}
    \widetilde{M}_2 = -\log_{2}\left(\frac{\sum_{P \in \mathcal{P}_2} \tr^4(\rho_{\mathrm{CMS}} P)}{\sum_{P \in \mathcal{P}_2} \tr^2(\rho_{\mathrm{CMS}} P)}\right),
\end{equation}
where $\mathcal{P}_2$ denotes the set of Pauli strings --- pairs $P_1 \otimes P_2$ where $P_i \in \left\{\mathds{1}_2, \vec{\sigma}\right\}$.

Absolute deviations of the central fit values from $\texttt{MadGraph}$ truth are below 0.03 for $C_{rr}$ and $D$, while relative deviations for $\widetilde{M}_{2}$ are below approximately 3\%. Coherent disagreements are a finite-training-sample effect; we have verified that they systematically decrease as the size of the training dataset increases. We warn that the envelope of results produced by fits with multiple toy datasets may not be centered at the truth value --- this is because imposing that the SDM extracted from a finite number of measurements is PSD (which we do in Equation~\eqref{eq:cholesky}) introduces a well-known bias~\cite{Bias}. We recommend studying this bias in Monte Carlo and ensuring that the available statistics are high enough to make it significantly smaller than other sources of uncertainty in the phase-space region of interest. We leave for future work the potential introduction of ``debiasers'' to our framework, such as the neural network in Ref.~\cite{Debias}; debiasers may aid deploying the idea presented here in processes for which data is sparse.

We presented a method capable of fitting an SDM continuously in production kinematics, based on the ``which is real'' philosophy of searching for broken symmetries in collider data. The spin basis, observables and regions of production phase space to be studied can be chosen after the fit. Studies on processes where millions of signal events are available suggest that the biases resulting from enforcing a physical SDM are small and the agreement with ground truth SDMs is satisfactory. In cases where smearing is not negligible, the method requires an unbinned unfolding step before use, but it can handle detection inefficiencies and sculpting of decay direction distributions from fiducial cuts. We conclude that ``which is real'' tomography can significantly enrich the program of studying polarized particles at colliders.

\begin{acknowledgments}
RPG thanks Jeremy Wilkinson and Shameer Ahmad for useful discussions on this idea and the possibility of obtaining a good continuous approximation of the detection efficiency, $\varepsilon(\Phi, \hat{q})$.
RPG is supported by a William Stone Research Fellowship from Peterhouse, University of Cambridge. AI agents were used for help with implementation of the main idea in Python and for help with creating Figure~\ref{fig:training-scheme} in TikZ. They were also used to draft the prose of Supplemental Material as a summary of implementation details contained in our code.

CGL wishes to thank Peterhouse for supporting the work undertaken.
\end{acknowledgments}

\bibliography{biblio}

\section*{End Matter}
\input{endmatter}

\end{document}


\title{Supplemental Material for\texorpdfstring{\\}{ }
Per-event quantum state tomography at particle colliders}
\author{Rados\l{}aw P. Grabarczyk}
\affiliation{Peterhouse, Trumpington Street, Cambridge CB2 1RD, UK}
\affiliation{Cavendish Laboratory, University of Cambridge, Cambridge CB3 0HE, UK}
\author{Christopher G. Lester}
\affiliation{Peterhouse, Trumpington Street, Cambridge CB2 1RD, UK}
\affiliation{Cavendish Laboratory, University of Cambridge, Cambridge CB3 0HE, UK}
\maketitle

We simulate both processes at $\sqrt{s}=13$~TeV. For each input $x$, we calculate the unweighted
mean $\bar x$ and standard deviation $\sigma_x$ in the training sample. We then replace $x$ by
$(x-\bar x)/\max(\sigma_x,10^{-6})$. We use SiLU activations~\cite{SILU}
in all hidden layers and train both networks with Schedule-Free AdamW~\cite{ScheduleFree}.

\section*{\texorpdfstring{$Z$}{Z}-boson spin states in \texorpdfstring{$pp\to Zjj$}{pp to Zjj}}

The network takes $\Phi=(p_{\mathrm T}^Z,y_Z,E_Z)$ as input and has three hidden layers of 256 nodes each.
From its nine real outputs we obtain the spin-density matrix (SDM) in the Collins--Soper basis using Eq.~(4) of the Letter.

At fixed $\Phi$, we average the \texttt{MadGraph} SDMs over partonic channels and dijet kinematics $\chi$.
Before applying the muon cuts, we divide the production sample into eight groups. Group $a$ contains
every eighth event starting with event $a$. For each fiducial event $i$, we find its 64 nearest neighbors
$\mathcal{N}_a(i)$ in each group, excluding its own production event. We use the Euclidean distance in
$(p_{\mathrm T}^Z/(50\,\mathrm{GeV}),y_Z)$. These variables fix $E_Z$ on shell. We rotate each event about
the beam to $\phi_Z=0$ and express the SDMs in a common Cartesian basis in the $Z$ rest frame.
With generator weights $w_j$,
\begin{equation}
    \operatorname{Re}\overline{\rho}(\Phi_i)
    = \int \mathrm{d}\mu(\chi\mid\Phi_i)\,\operatorname{Re}\rho_{\mathrm{MG}}(\Phi_i,\chi)
    \simeq \frac{1}{8}\sum_{a=1}^8
      \frac{\sum_{j\in\mathcal{N}_a(i)}w_j\,\operatorname{Re}\rho_{\mathrm{MG},j}}
           {\sum_{j\in\mathcal{N}_a(i)}w_j}.
    \label{eq:reference}
\end{equation}
Since $(\hat n\cdot\vec S)^2=\mathds{1}_3-\hat n\hat n^{\mathrm T}$, Eq.~(9) of the Letter gives
\begin{equation}
    g(\rho)=\lambda_{\max}(\operatorname{Re}\rho)-\lambda_{\min}(\operatorname{Re}\rho).
\end{equation}
We evaluate $g(\overline{\rho}(\Phi_i))$ and $g(\rho_{\mathrm{NN}}(\Phi_i))$ for each event, then average
each quantity in bins of $p_{\mathrm T}^Z$ with weights $w_i$. We obtain the \texttt{MadGraph}
jackknife uncertainties by omitting one group at a time.

\section*{Dileptonic \texorpdfstring{$pp\to t\bar t$}{pp to top pairs}}

The ten inputs are $m_{t\bar t}$, $\cos\theta_{t\bar t}$, $\sin\theta_{t\bar t}$,
$\beta=\sqrt{1-4m_t^2/m_{t\bar t}^2}$ and the laboratory $p_{\mathrm T}$, $y$ and $E$ of each quark.
We set $m_t=173$~GeV and measure $\theta_{t\bar t}$ from the $+z$ beam in the $t\bar t$ rest frame.
Before standardization, we replace $p_{\mathrm T}$ and $E$ by $\ln(1+p_{\mathrm T}/(50\,\mathrm{GeV}))$
and $\ln(1+E/(250\,\mathrm{GeV}))$, respectively.

The network has one hidden layer of 256 nodes. Its 32 outputs give the real and imaginary parts
of $L^\dagger(\Phi)$. We minimize the event-weighted mean of Eq.~(B2) with $\varepsilon=1$ and
spin-analyzing powers $\pm1$ for $\ell^\pm$. We shuffle the training events each epoch.
The defaults are 30 epochs, batches of up to 256, learning rate $10^{-3}$, $(\beta_1,\beta_2)=(0.9,0.999)$,
1490 warmup steps and no weight decay. We select the epoch with the lowest validation loss on fixed pairs.

At fixed $\Phi$, we average the \texttt{MadGraph} SDMs over partonic channels with weights proportional
to the product of the two parton densities and the squared matrix element. We rotate the fitted and
mixed SDMs to the chosen basis before taking the weighted mean $\rho_B$ in each bin $B$.
We use a 32-group jackknife for the \texttt{MadGraph} errors.

We calculate $C_{rr}$ in the helicity and beam bases with and without the $m_{t\bar t}>600$~GeV cut,
and $D$ in the helicity basis. We evaluate $\widetilde M_2(\rho_B)$ in the CMS helicity basis
both inclusively and for $|\cos\theta_{t\bar t}|<0.4$.

\bibliography{biblio}

%% file: endmatter.tex
\appendix
\setcounter{secnumdepth}{1}

\section{Derivation of the loss minimum}
\label{app:derivationoflossminimum}
Let
\begin{equation}
    y(\hat{q},\hat{q}', \Phi)
    = \frac{\tr\left(\rho_{\mathrm{NN}}(\Phi)\Gamma_{\hat{q}}\right)}
           {\tr\left(\rho_{\mathrm{NN}}(\Phi)\Gamma_{\hat{q}}\right)
            +\tr\left(\rho_{\mathrm{NN}}(\Phi)\Gamma_{\hat{q}'}\right)}.
\end{equation}
Note that this substitution enforces a pointwise constraint $y(\hat{q}, \hat{q}',\Phi) + y(\hat{q}', \hat{q}, \Phi) = 1$. We include this constraint using a pointwise Lagrange multiplier $\lambda(\hat{q},\hat{q}', \Phi)$. For simplicity, let us denote by $\int$ the three integrals over angles and $\Phi$. The minimization problem becomes
\begin{align}
    \mathcal{L}[y, \lambda]
    &= -\int p_{\mathrm{joint}}(\hat{q},\hat{q}',\Phi)
              \ln y(\hat{q},\hat{q}', \Phi) \\
    &\quad +\int \lambda(\hat{q},\hat{q}', \Phi)
        \left(y(\hat{q},\hat{q}',\Phi)+y(\hat{q}',\hat{q},\Phi)-1\right).\nonumber
\end{align}
Write
\begin{align}
    p_{ab}(\Phi) &= p_{\mathrm{joint}}(\hat{q}_a,\hat{q}_b,\Phi),\\
    y_{ab}(\Phi) &= y(\hat{q}_a,\hat{q}_b, \Phi),\\
    \lambda_{ab}(\Phi) &= \lambda(\hat{q}_a,\hat{q}_b, \Phi).
\end{align}
Extremizing w.r.t.\ $y$ yields
\begin{align}
     \frac{\delta\mathcal{L}[y, \lambda]}{\delta y_{ab}(\Phi)}&
         = -\frac{p_{ab}(\Phi)}{y_{ab}(\Phi)}
         +\lambda_{ab}(\Phi)+\lambda_{ba}(\Phi) = 0,\\
    &\Rightarrow\quad
    y_{ab}(\Phi)
    = \frac{p_{ab}(\Phi)}{\lambda_{ab}(\Phi)+\lambda_{ba}(\Phi)}.
\end{align}
Substituting into the constraint yields
\begin{align}
    \lambda_{ab}(\Phi) +  \lambda_{ba}(\Phi) &= p_{ab}(\Phi) + p_{ba}(\Phi),\\
    \Rightarrow\quad
    y_{ab}(\Phi) &= \frac{p_{ab}(\Phi)}{p_{ab}(\Phi)+p_{ba}(\Phi)},
\end{align}
which is the desired relation.

The second variation of $\mathcal{L}[y, \lambda]$ is
\begin{equation}
    \delta^2 \mathcal{L}[y, \lambda]
    = \int \frac{p_{ab}(\Phi)}{y_{ab}(\Phi)^2} (\delta y_{ab}(\Phi))^2 \geq 0,
\end{equation}
thus the loss is convex in $y$ and the stationary point is the global minimum.

\section{Generalization to multiple particles}
\label{app:multiparticle}
For $n$ particles, we consider the joint probability of decays $p(\hat{q}_1, \hat{q}_2, \ldots, \hat{q}_n) \equiv p(\{\hat{q}\})$. With the efficiency factor and acceptance functions now expressed as $\varepsilon(\Phi, \{\hat{q}\})$ and $f(\Phi, \{\hat{q}\})$ respectively, the joint probability is given by
\begin{align}
    p(\{\hat{q}\})
    = \frac{1}{\mathcal{N}(\rho)} \int \mathrm{d}\mu(\Phi)
       &\tr(\rho \Gamma^{1}_{\hat{q}_1} \otimes \Gamma^{2}_{\hat{q}_2}
            \cdots \otimes \cdots \Gamma^{n}_{\hat{q}_n}) \notag\\
    &\times \varepsilon(\Phi, \{\hat{q}\}) f(\Phi, \{\hat{q}\}).
    \label{eq:generalisation}
\end{align}
We define $\Gamma^n _{\{\hat{q}\}}= \Gamma^{1}_{\hat{q}_1} \otimes \Gamma^{2}_{\hat{q}_2} \cdots \otimes \cdots \Gamma^{n}_{\hat{q}_n}$. The method proceeds as follows: all decay directions are sampled uniformly at once until the new fake event is accepted; the new, fake decay directions are collectively labeled $\{\hat{q}'\}$. For each event, the loss function is incremented by
\begin{equation}
    \Delta \mathcal{L} = \varepsilon(\Phi, \{\hat{q'}\}) \log\left(1 + \frac{\tr(\rho_{\mathrm{NN}}(\Phi) \Gamma^n _{\{\hat{q}'\}})}{\tr(\rho_{\mathrm{NN}}(\Phi) \Gamma^n _{\{\hat{q}\}})}\right).
\end{equation}
Note that since the proof of Appendix~\ref{app:derivationoflossminimum} does not rely on the number of angular integrals or the dimensionality of $\hat{q}$, the argument for its minimization trivially generalizes to this case.

%% file: main.bbl
\begin{thebibliography}{26}%
\makeatletter
\providecommand \@ifxundefined [1]{%
 \@ifx{#1\undefined}
}%
\providecommand \@ifnum [1]{%
 \ifnum #1\expandafter \@firstoftwo
 \else \expandafter \@secondoftwo
 \fi
}%
\providecommand \@ifx [1]{%
 \ifx #1\expandafter \@firstoftwo
 \else \expandafter \@secondoftwo
 \fi
}%
\providecommand \natexlab [1]{#1}%
\providecommand \enquote  [1]{``#1''}%
\providecommand \bibnamefont  [1]{#1}%
\providecommand \bibfnamefont [1]{#1}%
\providecommand \citenamefont [1]{#1}%
\providecommand \href@noop [0]{\@secondoftwo}%
\providecommand \href [0]{\begingroup \@sanitize@url \@href}%
\providecommand \@href[1]{\@@startlink{#1}\@@href}%
\providecommand \@@href[1]{\endgroup#1\@@endlink}%
\providecommand \@sanitize@url [0]{\catcode `\\12\catcode `\$12\catcode
  `\&12\catcode `\#12\catcode `\^12\catcode `\_12\catcode `\%12\relax}%
\providecommand \@@startlink[1]{}%
\providecommand \@@endlink[0]{}%
\providecommand \url  [0]{\begingroup\@sanitize@url \@url }%
\providecommand \@url [1]{\endgroup\@href {#1}{\urlprefix }}%
\providecommand \urlprefix  [0]{URL }%
\providecommand \Eprint [0]{\href }%
\providecommand \doibase [0]{https://doi.org/}%
\providecommand \selectlanguage [0]{\@gobble}%
\providecommand \bibinfo  [0]{\@secondoftwo}%
\providecommand \bibfield  [0]{\@secondoftwo}%
\providecommand \translation [1]{[#1]}%
\providecommand \BibitemOpen [0]{}%
\providecommand \bibitemStop [0]{}%
\providecommand \bibitemNoStop [0]{.\EOS\space}%
\providecommand \EOS [0]{\spacefactor3000\relax}%
\providecommand \BibitemShut  [1]{\csname bibitem#1\endcsname}%
\let\auto@bib@innerbib\@empty
\bibitem [{\citenamefont {Barr}\ \emph {et~al.}(2024)\citenamefont {Barr},
  \citenamefont {Fabbrichesi}, \citenamefont {Floreanini}, \citenamefont
  {Gabrielli},\ and\ \citenamefont {Marzola}}]{review}%
  \BibitemOpen
  \bibfield  {author} {\bibinfo {author} {\bibfnamefont {A.~J.}\ \bibnamefont
  {Barr}}, \bibinfo {author} {\bibfnamefont {M.}~\bibnamefont {Fabbrichesi}},
  \bibinfo {author} {\bibfnamefont {R.}~\bibnamefont {Floreanini}}, \bibinfo
  {author} {\bibfnamefont {E.}~\bibnamefont {Gabrielli}},\ and\ \bibinfo
  {author} {\bibfnamefont {L.}~\bibnamefont {Marzola}},\ }\href@noop {}
  {\bibinfo {title} {Quantum entanglement and {B}ell inequality violation at
  colliders}} (\bibinfo {year} {2024}),\ \Eprint
  {https://arxiv.org/abs/2402.07972} {arXiv:2402.07972 [hep-ph]} \BibitemShut
  {NoStop}%
\bibitem [{\citenamefont {Ashby-Pickering}\ \emph {et~al.}(2023)\citenamefont
  {Ashby-Pickering}, \citenamefont {Barr},\ and\ \citenamefont
  {Wierzchucka}}]{BarrTomography}%
  \BibitemOpen
  \bibfield  {author} {\bibinfo {author} {\bibfnamefont {R.}~\bibnamefont
  {Ashby-Pickering}}, \bibinfo {author} {\bibfnamefont {A.~J.}\ \bibnamefont
  {Barr}},\ and\ \bibinfo {author} {\bibfnamefont {A.}~\bibnamefont
  {Wierzchucka}},\ }\bibfield  {title} {\bibinfo {title} {{Quantum state
  tomography, entanglement detection and Bell violation prospects in weak
  decays of massive particles}},\ }\href
  {https://doi.org/10.1007/JHEP05(2023)020} {\bibfield  {journal} {\bibinfo
  {journal} {JHEP}\ }\textbf {\bibinfo {volume} {2023}}\bibfield  {number}
  {\bibinfo  {number} { (5)},\ \bibinfo {pages} {020}},\ }\bibinfo {note}
  {[Erratum: JHEP 03, 166 (2026)]},\ \Eprint {https://arxiv.org/abs/2209.13990}
  {arXiv:2209.13990 [quant-ph]} \BibitemShut {NoStop}%
\bibitem [{\citenamefont {Fabbrichesi}\ \emph {et~al.}(2025)\citenamefont
  {Fabbrichesi}, \citenamefont {Low},\ and\ \citenamefont
  {Marzola}}]{DensityMatrixNiftyTool}%
  \BibitemOpen
  \bibfield  {author} {\bibinfo {author} {\bibfnamefont {M.}~\bibnamefont
  {Fabbrichesi}}, \bibinfo {author} {\bibfnamefont {M.}~\bibnamefont {Low}},\
  and\ \bibinfo {author} {\bibfnamefont {L.}~\bibnamefont {Marzola}},\
  }\bibfield  {title} {\bibinfo {title} {{Trace distance between density
  matrices: A nifty tool in new-physics searches}},\ }\href
  {https://doi.org/10.1103/kdmh-3yb4} {\bibfield  {journal} {\bibinfo
  {journal} {Phys. Rev. D}\ }\textbf {\bibinfo {volume} {112}},\ \bibinfo
  {pages} {013003} (\bibinfo {year} {2025})},\ \Eprint
  {https://arxiv.org/abs/2501.03311} {arXiv:2501.03311 [hep-ph]} \BibitemShut
  {NoStop}%
\bibitem [{\citenamefont {Del~Gratta}\ \emph
  {et~al.}(2026{\natexlab{a}})\citenamefont {Del~Gratta}, \citenamefont
  {Fabbri}, \citenamefont {Grossi}, \citenamefont {Maltoni}, \citenamefont
  {Pagani}, \citenamefont {Pelliccioli},\ and\ \citenamefont
  {Vicini}}]{NLOTomography}%
  \BibitemOpen
  \bibfield  {author} {\bibinfo {author} {\bibfnamefont {M.}~\bibnamefont
  {Del~Gratta}}, \bibinfo {author} {\bibfnamefont {F.}~\bibnamefont {Fabbri}},
  \bibinfo {author} {\bibfnamefont {M.}~\bibnamefont {Grossi}}, \bibinfo
  {author} {\bibfnamefont {F.}~\bibnamefont {Maltoni}}, \bibinfo {author}
  {\bibfnamefont {D.}~\bibnamefont {Pagani}}, \bibinfo {author} {\bibfnamefont
  {G.}~\bibnamefont {Pelliccioli}},\ and\ \bibinfo {author} {\bibfnamefont
  {A.}~\bibnamefont {Vicini}},\ }\bibfield  {title} {\bibinfo {title} {{Z-boson
  quantum tomography at next-to-leading order}},\ }\href
  {https://doi.org/10.1007/JHEP02(2026)056} {\bibfield  {journal} {\bibinfo
  {journal} {JHEP}\ }\textbf {\bibinfo {volume} {2026}}\bibfield  {number}
  {\bibinfo  {number} { (2)},\ \bibinfo {pages} {056}},\ }\Eprint
  {https://arxiv.org/abs/2509.20456} {arXiv:2509.20456 [hep-ph]} \BibitemShut
  {NoStop}%
\bibitem [{\citenamefont {Grossi}\ \emph {et~al.}(2024)\citenamefont {Grossi},
  \citenamefont {Pelliccioli},\ and\ \citenamefont {Vicini}}]{NLOTomography2}%
  \BibitemOpen
  \bibfield  {author} {\bibinfo {author} {\bibfnamefont {M.}~\bibnamefont
  {Grossi}}, \bibinfo {author} {\bibfnamefont {G.}~\bibnamefont
  {Pelliccioli}},\ and\ \bibinfo {author} {\bibfnamefont {A.}~\bibnamefont
  {Vicini}},\ }\bibfield  {title} {\bibinfo {title} {{From angular coefficients
  to quantum observables: a phenomenological appraisal in di-boson systems}},\
  }\href {https://doi.org/10.1007/JHEP12(2024)120} {\bibfield  {journal}
  {\bibinfo  {journal} {JHEP}\ }\textbf {\bibinfo {volume} {2024}}\bibfield
  {number} {\bibinfo  {number} { (12)},\ \bibinfo {pages} {120}},\ }\Eprint
  {https://arxiv.org/abs/2409.16731} {arXiv:2409.16731 [hep-ph]} \BibitemShut
  {NoStop}%
\bibitem [{\citenamefont {Roberts}\ \emph {et~al.}(2026)\citenamefont
  {Roberts}, \citenamefont {Dougan}, \citenamefont {Oh},\ and\ \citenamefont
  {Shaw}}]{ManchesterTomographyEFT}%
  \BibitemOpen
  \bibfield  {author} {\bibinfo {author} {\bibfnamefont {A.}~\bibnamefont
  {Roberts}}, \bibinfo {author} {\bibfnamefont {P.}~\bibnamefont {Dougan}},
  \bibinfo {author} {\bibfnamefont {A.}~\bibnamefont {Oh}},\ and\ \bibinfo
  {author} {\bibfnamefont {S.}~\bibnamefont {Shaw}},\ }\href@noop {} {\bibinfo
  {title} {{Odd Physics Off the Diagonal: Constraining CP-violating SMEFT with
  Quantum Tomography}}} (\bibinfo {year} {2026}),\ \Eprint
  {https://arxiv.org/abs/2604.21857} {arXiv:2604.21857 [hep-ph]} \BibitemShut
  {NoStop}%
\bibitem [{\citenamefont {Singh}\ \emph {et~al.}(2026)\citenamefont {Singh}
  \emph {et~al.}}]{BayesianDensity}%
  \BibitemOpen
  \bibfield  {author} {\bibinfo {author} {\bibfnamefont {B.}~\bibnamefont
  {Singh}} \emph {et~al.},\ }\href@noop {} {\bibinfo {title} {{Direct Bayesian
  Inference of Helicity Amplitudes from Detector-Level Scattering Data}}}
  (\bibinfo {year} {2026}),\ \Eprint {https://arxiv.org/abs/2608.27683}
  {arXiv:2608.27683 [nucl-ex]} \BibitemShut {NoStop}%
\bibitem [{\citenamefont {Pelliccioli}\ and\ \citenamefont
  {Re}(2026)}]{SMEFTPellicoli}%
  \BibitemOpen
  \bibfield  {author} {\bibinfo {author} {\bibfnamefont {G.}~\bibnamefont
  {Pelliccioli}}\ and\ \bibinfo {author} {\bibfnamefont {E.}~\bibnamefont
  {Re}},\ }\bibfield  {title} {\bibinfo {title} {{SMEFT effects on spin
  correlations and entanglement at NLO QCD in diboson production at hadron
  colliders}},\ }\href {https://doi.org/10.1103/mr8r-bvcd} {\bibfield
  {journal} {\bibinfo  {journal} {Phys. Rev. D}\ }\textbf {\bibinfo {volume}
  {113}},\ \bibinfo {pages} {093005} (\bibinfo {year} {2026})},\ \Eprint
  {https://arxiv.org/abs/2601.09540} {arXiv:2601.09540 [hep-ph]} \BibitemShut
  {NoStop}%
\bibitem [{\citenamefont {Del~Gratta}\ \emph
  {et~al.}(2026{\natexlab{b}})\citenamefont {Del~Gratta}, \citenamefont
  {Maltoni}, \citenamefont {Pagani},\ and\ \citenamefont
  {Pelliccioli}}]{NLOTomography3}%
  \BibitemOpen
  \bibfield  {author} {\bibinfo {author} {\bibfnamefont {M.}~\bibnamefont
  {Del~Gratta}}, \bibinfo {author} {\bibfnamefont {F.}~\bibnamefont {Maltoni}},
  \bibinfo {author} {\bibfnamefont {D.}~\bibnamefont {Pagani}},\ and\ \bibinfo
  {author} {\bibfnamefont {G.}~\bibnamefont {Pelliccioli}},\ }\href@noop {}
  {\bibinfo {title} {{Limitations of quantum tomography in Higgs-boson decays
  to four leptons}}} (\bibinfo {year} {2026}{\natexlab{b}}),\ \Eprint
  {https://arxiv.org/abs/2609.25217} {arXiv:2609.25217 [hep-ph]} \BibitemShut
  {NoStop}%
\bibitem [{\citenamefont {Aad}\ \emph {et~al.}(2024{\natexlab{a}})\citenamefont
  {Aad} \emph {et~al.}}]{ZBosonATLASAngular}%
  \BibitemOpen
  \bibfield  {author} {\bibinfo {author} {\bibfnamefont {G.}~\bibnamefont
  {Aad}} \emph {et~al.} (\bibinfo {collaboration} {ATLAS}),\ }\bibfield
  {title} {\bibinfo {title} {{A precise measurement of the Z-boson
  double-differential transverse momentum and rapidity distributions in the
  full phase space of the decay leptons with the ATLAS experiment
  at~$\sqrt{s}=8$~TeV}},\ }\href
  {https://doi.org/10.1140/epjc/s10052-024-12438-w} {\bibfield  {journal}
  {\bibinfo  {journal} {Eur. Phys. J. C}\ }\textbf {\bibinfo {volume} {84}},\
  \bibinfo {pages} {315} (\bibinfo {year} {2024}{\natexlab{a}})},\ \Eprint
  {https://arxiv.org/abs/2309.09318} {arXiv:2309.09318 [hep-ex]} \BibitemShut
  {NoStop}%
\bibitem [{\citenamefont {Hayrapetyan}\ \emph {et~al.}(2024)\citenamefont
  {Hayrapetyan} \emph {et~al.}}]{CMSttbarSDM}%
  \BibitemOpen
  \bibfield  {author} {\bibinfo {author} {\bibfnamefont {A.}~\bibnamefont
  {Hayrapetyan}} \emph {et~al.} (\bibinfo {collaboration} {CMS}),\ }\bibfield
  {title} {\bibinfo {title} {{Measurements of polarization and spin correlation
  and observation of entanglement in top quark pairs using
  $\mathrm{lepton}+\text{jets}$ events from proton-proton collisions at
  $\sqrt{s}=13\text{ }\text{ }\mathrm{TeV}$}},\ }\href
  {https://doi.org/10.1103/PhysRevD.110.112016} {\bibfield  {journal} {\bibinfo
   {journal} {Phys. Rev. D}\ }\textbf {\bibinfo {volume} {110}},\ \bibinfo
  {pages} {112016} (\bibinfo {year} {2024})},\ \Eprint
  {https://arxiv.org/abs/2409.11067} {arXiv:2409.11067 [hep-ex]} \BibitemShut
  {NoStop}%
\bibitem [{\citenamefont {Aad}\ \emph {et~al.}(2024{\natexlab{b}})\citenamefont
  {Aad} \emph {et~al.}}]{ATLASttbar}%
  \BibitemOpen
  \bibfield  {author} {\bibinfo {author} {\bibfnamefont {G.}~\bibnamefont
  {Aad}} \emph {et~al.} (\bibinfo {collaboration} {ATLAS}),\ }\bibfield
  {title} {\bibinfo {title} {{Observation of quantum entanglement with top
  quarks at the {ATLAS} detector}},\ }\href
  {https://doi.org/10.1038/s41586-024-07824-z} {\bibfield  {journal} {\bibinfo
  {journal} {Nature}\ }\textbf {\bibinfo {volume} {633}},\ \bibinfo {pages}
  {542} (\bibinfo {year} {2024}{\natexlab{b}})},\ \Eprint
  {https://arxiv.org/abs/2311.07288} {arXiv:2311.07288 [hep-ex]} \BibitemShut
  {NoStop}%
\bibitem [{\citenamefont {Aaij}\ \emph {et~al.}(2024)\citenamefont {Aaij} \emph
  {et~al.}}]{LHCb1}%
  \BibitemOpen
  \bibfield  {author} {\bibinfo {author} {\bibfnamefont {R.}~\bibnamefont
  {Aaij}} \emph {et~al.} (\bibinfo {collaboration} {LHCb}),\ }\bibfield
  {title} {\bibinfo {title} {{Comprehensive analysis of local and nonlocal
  amplitudes in the $B^0\rightarrow K^{*0}\mu^+\mu^-$ decay}},\ }\href
  {https://doi.org/10.1007/JHEP09(2024)026} {\bibfield  {journal} {\bibinfo
  {journal} {JHEP}\ }\textbf {\bibinfo {volume} {2024}}\bibfield  {number}
  {\bibinfo  {number} { (9)},\ \bibinfo {pages} {026}},\ }\bibinfo {note}
  {[Erratum: JHEP 05, 208 (2025)]},\ \Eprint {https://arxiv.org/abs/2405.17347}
  {arXiv:2405.17347 [hep-ex]} \BibitemShut {NoStop}%
\bibitem [{\citenamefont {Aaij}\ \emph {et~al.}(2020)\citenamefont {Aaij} \emph
  {et~al.}}]{LHCb2}%
  \BibitemOpen
  \bibfield  {author} {\bibinfo {author} {\bibfnamefont {R.}~\bibnamefont
  {Aaij}} \emph {et~al.} (\bibinfo {collaboration} {LHCb}),\ }\bibfield
  {title} {\bibinfo {title} {{Measurement of the $\Lambda^0_b\rightarrow
  J/\psi\Lambda$ angular distribution and the $\Lambda^0_b$ polarisation in
  $pp$ collisions}},\ }\href {https://doi.org/10.1007/JHEP06(2020)110}
  {\bibfield  {journal} {\bibinfo  {journal} {JHEP}\ }\textbf {\bibinfo
  {volume} {2020}}\bibfield  {number} {\bibinfo  {number} { (6)},\ \bibinfo
  {pages} {110}},\ }\Eprint {https://arxiv.org/abs/2004.10563}
  {arXiv:2004.10563 [hep-ex]} \BibitemShut {NoStop}%
\bibitem [{\citenamefont {Andreassen}\ \emph {et~al.}(2020)\citenamefont
  {Andreassen}, \citenamefont {Komiske}, \citenamefont {Metodiev},
  \citenamefont {Nachman},\ and\ \citenamefont {Thaler}}]{Omnifold}%
  \BibitemOpen
  \bibfield  {author} {\bibinfo {author} {\bibfnamefont {A.}~\bibnamefont
  {Andreassen}}, \bibinfo {author} {\bibfnamefont {P.~T.}\ \bibnamefont
  {Komiske}}, \bibinfo {author} {\bibfnamefont {E.~M.}\ \bibnamefont
  {Metodiev}}, \bibinfo {author} {\bibfnamefont {B.}~\bibnamefont {Nachman}},\
  and\ \bibinfo {author} {\bibfnamefont {J.}~\bibnamefont {Thaler}},\
  }\bibfield  {title} {\bibinfo {title} {{OmniFold: A Method to Simultaneously
  Unfold All Observables}},\ }\href
  {https://doi.org/10.1103/PhysRevLett.124.182001} {\bibfield  {journal}
  {\bibinfo  {journal} {Phys. Rev. Lett.}\ }\textbf {\bibinfo {volume} {124}},\
  \bibinfo {pages} {182001} (\bibinfo {year} {2020})}\BibitemShut {NoStop}%
\bibitem [{\citenamefont {Tombs}\ and\ \citenamefont
  {Lester}(2022)}]{LesterTombs}%
  \BibitemOpen
  \bibfield  {author} {\bibinfo {author} {\bibfnamefont {R.}~\bibnamefont
  {Tombs}}\ and\ \bibinfo {author} {\bibfnamefont {C.~G.}\ \bibnamefont
  {Lester}},\ }\bibfield  {title} {\bibinfo {title} {{A method to challenge
  symmetries in data with self-supervised learning}},\ }\href
  {https://doi.org/10.1088/1748-0221/17/08/P08024} {\bibfield  {journal}
  {\bibinfo  {journal} {JINST}\ }\textbf {\bibinfo {volume} {17}}\bibfield
  {number} {\bibinfo  {number} { (08)},\ \bibinfo {pages} {P08024}},\ }\Eprint
  {https://arxiv.org/abs/2111.05442} {arXiv:2111.05442 [hep-ph]} \BibitemShut
  {NoStop}%
\bibitem [{\citenamefont {Wilkinson}(2026)}]{JeremysThesis}%
  \BibitemOpen
  \bibfield  {author} {\bibinfo {author} {\bibfnamefont {J.~J.~H.}\
  \bibnamefont {Wilkinson}},\ }\emph {\bibinfo {title} {{The application of
  divergence-based inference in collider experiments and detector
  calibrations}}},\ \href@noop {} {Ph.D. thesis},\ \bibinfo  {school}
  {University of Cambridge} (\bibinfo {year} {2026})\BibitemShut {NoStop}%
\bibitem [{\citenamefont {Alwall}\ \emph {et~al.}(2014)\citenamefont {Alwall},
  \citenamefont {Frederix}, \citenamefont {Frixione}, \citenamefont {Hirschi},
  \citenamefont {Maltoni}, \citenamefont {Mattelaer}, \citenamefont {Shao},
  \citenamefont {Stelzer}, \citenamefont {Torrielli},\ and\ \citenamefont
  {Zaro}}]{MadGraph}%
  \BibitemOpen
  \bibfield  {author} {\bibinfo {author} {\bibfnamefont {J.}~\bibnamefont
  {Alwall}}, \bibinfo {author} {\bibfnamefont {R.}~\bibnamefont {Frederix}},
  \bibinfo {author} {\bibfnamefont {S.}~\bibnamefont {Frixione}}, \bibinfo
  {author} {\bibfnamefont {V.}~\bibnamefont {Hirschi}}, \bibinfo {author}
  {\bibfnamefont {F.}~\bibnamefont {Maltoni}}, \bibinfo {author} {\bibfnamefont
  {O.}~\bibnamefont {Mattelaer}}, \bibinfo {author} {\bibfnamefont {H.-S.}\
  \bibnamefont {Shao}}, \bibinfo {author} {\bibfnamefont {T.}~\bibnamefont
  {Stelzer}}, \bibinfo {author} {\bibfnamefont {P.}~\bibnamefont {Torrielli}},\
  and\ \bibinfo {author} {\bibfnamefont {M.}~\bibnamefont {Zaro}},\ }\bibfield
  {title} {\bibinfo {title} {The automated computation of tree-level and
  next-to-leading order differential cross sections, and their matching to
  parton shower simulations},\ }\href {https://doi.org/10.1007/jhep07(2014)079}
  {\bibfield  {journal} {\bibinfo  {journal} {JHEP}\ }\textbf {\bibinfo
  {volume} {2014}}\bibinfo  {number} { (7)},\ \bibinfo {pages}
  {079}}\BibitemShut {NoStop}%
\bibitem [{\citenamefont {Artoisenet}\ \emph {et~al.}(2013)\citenamefont
  {Artoisenet}, \citenamefont {Frederix}, \citenamefont {Mattelaer},\ and\
  \citenamefont {Rietkerk}}]{MadSpin}%
  \BibitemOpen
\bibfield  {number} {  }\bibfield  {author} {\bibinfo {author} {\bibfnamefont
  {P.}~\bibnamefont {Artoisenet}}, \bibinfo {author} {\bibfnamefont
  {R.}~\bibnamefont {Frederix}}, \bibinfo {author} {\bibfnamefont
  {O.}~\bibnamefont {Mattelaer}},\ and\ \bibinfo {author} {\bibfnamefont
  {R.}~\bibnamefont {Rietkerk}},\ }\bibfield  {title} {\bibinfo {title}
  {{Automatic spin-entangled decays of heavy resonances in {M}onte {C}arlo
  simulations}},\ }\href {https://doi.org/10.1007/JHEP03(2013)015} {\bibfield
  {journal} {\bibinfo  {journal} {JHEP}\ }\textbf {\bibinfo {volume}
  {2013}}\bibfield  {number} {\bibinfo  {number} { (3)},\ \bibinfo {pages}
  {015}},\ }\Eprint {https://arxiv.org/abs/1212.3460} {arXiv:1212.3460
  [hep-ph]} \BibitemShut {NoStop}%
\bibitem [{\citenamefont {Durupt}\ \emph {et~al.}(2026)\citenamefont {Durupt},
  \citenamefont {Maltoni},\ and\ \citenamefont {Mattelaer}}]{DuruptDensity}%
  \BibitemOpen
  \bibfield  {author} {\bibinfo {author} {\bibfnamefont {V.}~\bibnamefont
  {Durupt}}, \bibinfo {author} {\bibfnamefont {F.}~\bibnamefont {Maltoni}},\
  and\ \bibinfo {author} {\bibfnamefont {O.}~\bibnamefont {Mattelaer}},\
  }\bibfield  {title} {\bibinfo {title} {{Automated computation of spin-density
  matrices and quantum observables for collider physics}},\ }\href
  {https://doi.org/10.1007/JHEP04(2026)103} {\bibfield  {journal} {\bibinfo
  {journal} {JHEP}\ }\textbf {\bibinfo {volume} {2026}}\bibfield  {number}
  {\bibinfo  {number} { (4)},\ \bibinfo {pages} {103}},\ }\Eprint
  {https://arxiv.org/abs/2510.17730} {arXiv:2510.17730 [hep-ph]} \BibitemShut
  {NoStop}%
\bibitem [{\citenamefont {Collins}\ and\ \citenamefont
  {Soper}(1977)}]{CollinsSoper}%
  \BibitemOpen
  \bibfield  {author} {\bibinfo {author} {\bibfnamefont {J.~C.}\ \bibnamefont
  {Collins}}\ and\ \bibinfo {author} {\bibfnamefont {D.~E.}\ \bibnamefont
  {Soper}},\ }\bibfield  {title} {\bibinfo {title} {{Angular distribution of
  dileptons in high-energy hadron collisions}},\ }\href
  {https://doi.org/10.1103/PhysRevD.16.2219} {\bibfield  {journal} {\bibinfo
  {journal} {Phys. Rev. D}\ }\textbf {\bibinfo {volume} {16}},\ \bibinfo
  {pages} {2219} (\bibinfo {year} {1977})}\BibitemShut {NoStop}%
\bibitem [{\citenamefont {{CMS Collaboration}}(2025)}]{MagicCMS}%
  \BibitemOpen
  \bibfield  {author} {\bibinfo {author} {\bibnamefont {{CMS Collaboration}}},\
  }\href {https://cds.cern.ch/record/2926751} {\emph {\bibinfo {title}
  {{Observation of magic states of top quark pairs produced in proton-proton
  collisions at $\sqrt{s}=13~\mathrm{TeV}$}}}},\ \bibinfo {type} {Tech. Rep.}\
  \bibinfo {number} {CMS-PAS-TOP-25-001}\ (\bibinfo  {institution} {CERN},\
  \bibinfo {address} {Geneva},\ \bibinfo {year} {2025})\BibitemShut {NoStop}%
\bibitem [{\citenamefont {Lam}\ and\ \citenamefont {Tung}(1980)}]{LamTung}%
  \BibitemOpen
  \bibfield  {author} {\bibinfo {author} {\bibfnamefont {C.~S.}\ \bibnamefont
  {Lam}}\ and\ \bibinfo {author} {\bibfnamefont {W.-K.}\ \bibnamefont {Tung}},\
  }\bibfield  {title} {\bibinfo {title} {{Parton-model relation without
  quantum-chromodynamic modifications in lepton pair production}},\ }\href
  {https://doi.org/10.1103/PhysRevD.21.2712} {\bibfield  {journal} {\bibinfo
  {journal} {Phys. Rev. D}\ }\textbf {\bibinfo {volume} {21}},\ \bibinfo
  {pages} {2712} (\bibinfo {year} {1980})}\BibitemShut {NoStop}%
\bibitem [{\citenamefont {White}\ and\ \citenamefont
  {White}(2024)}]{MagicTopQuarks}%
  \BibitemOpen
  \bibfield  {author} {\bibinfo {author} {\bibfnamefont {C.~D.}\ \bibnamefont
  {White}}\ and\ \bibinfo {author} {\bibfnamefont {M.~J.}\ \bibnamefont
  {White}},\ }\bibfield  {title} {\bibinfo {title} {{Magic states of top
  quarks}},\ }\href {https://doi.org/10.1103/PhysRevD.110.116016} {\bibfield
  {journal} {\bibinfo  {journal} {Phys. Rev. D}\ }\textbf {\bibinfo {volume}
  {110}},\ \bibinfo {pages} {116016} (\bibinfo {year} {2024})},\ \Eprint
  {https://arxiv.org/abs/2406.07321} {arXiv:2406.07321 [hep-ph]} \BibitemShut
  {NoStop}%
\bibitem [{\citenamefont {Schwemmer}\ \emph {et~al.}(2015)\citenamefont
  {Schwemmer}, \citenamefont {Knips}, \citenamefont {Richart}, \citenamefont
  {Weinfurter}, \citenamefont {Moroder}, \citenamefont {Kleinmann},\ and\
  \citenamefont {G{\"u}hne}}]{Bias}%
  \BibitemOpen
  \bibfield  {author} {\bibinfo {author} {\bibfnamefont {C.}~\bibnamefont
  {Schwemmer}}, \bibinfo {author} {\bibfnamefont {L.}~\bibnamefont {Knips}},
  \bibinfo {author} {\bibfnamefont {D.}~\bibnamefont {Richart}}, \bibinfo
  {author} {\bibfnamefont {H.}~\bibnamefont {Weinfurter}}, \bibinfo {author}
  {\bibfnamefont {T.}~\bibnamefont {Moroder}}, \bibinfo {author} {\bibfnamefont
  {M.}~\bibnamefont {Kleinmann}},\ and\ \bibinfo {author} {\bibfnamefont
  {O.}~\bibnamefont {G{\"u}hne}},\ }\bibfield  {title} {\bibinfo {title}
  {{Systematic Errors in Current Quantum State Tomography Tools}},\ }\href
  {https://doi.org/10.1103/PhysRevLett.114.080403} {\bibfield  {journal}
  {\bibinfo  {journal} {Phys. Rev. Lett.}\ }\textbf {\bibinfo {volume} {114}},\
  \bibinfo {pages} {080403} (\bibinfo {year} {2015})},\ \Eprint
  {https://arxiv.org/abs/1310.8465} {arXiv:1310.8465 [quant-ph]} \BibitemShut
  {NoStop}%
\bibitem [{\citenamefont {Palmieri}\ \emph {et~al.}(2024)\citenamefont
  {Palmieri}, \citenamefont {M{\"u}ller-Rigat}, \citenamefont {Srivastava},
  \citenamefont {Lewenstein}, \citenamefont {Rajchel-Mieldzio{\'c}},\ and\
  \citenamefont {P{\l}odzie{\'n}}}]{Debias}%
  \BibitemOpen
  \bibfield  {author} {\bibinfo {author} {\bibfnamefont {A.~M.}\ \bibnamefont
  {Palmieri}}, \bibinfo {author} {\bibfnamefont {G.}~\bibnamefont
  {M{\"u}ller-Rigat}}, \bibinfo {author} {\bibfnamefont {A.~K.}\ \bibnamefont
  {Srivastava}}, \bibinfo {author} {\bibfnamefont {M.}~\bibnamefont
  {Lewenstein}}, \bibinfo {author} {\bibfnamefont {G.}~\bibnamefont
  {Rajchel-Mieldzio{\'c}}},\ and\ \bibinfo {author} {\bibfnamefont
  {M.}~\bibnamefont {P{\l}odzie{\'n}}},\ }\bibfield  {title} {\bibinfo {title}
  {{Enhancing quantum state tomography via resource-efficient attention-based
  neural networks}},\ }\href {https://doi.org/10.1103/PhysRevResearch.6.033248}
  {\bibfield  {journal} {\bibinfo  {journal} {Phys. Rev. Res.}\ }\textbf
  {\bibinfo {volume} {6}},\ \bibinfo {pages} {033248} (\bibinfo {year}
  {2024})},\ \Eprint {https://arxiv.org/abs/2309.10616} {arXiv:2309.10616
  [quant-ph]} \BibitemShut {NoStop}%
\end{thebibliography}%


\begin{thebibliography}{2}%
\makeatletter
\providecommand \@ifxundefined [1]{%
 \@ifx{#1\undefined}
}%
\providecommand \@ifnum [1]{%
 \ifnum #1\expandafter \@firstoftwo
 \else \expandafter \@secondoftwo
 \fi
}%
\providecommand \@ifx [1]{%
 \ifx #1\expandafter \@firstoftwo
 \else \expandafter \@secondoftwo
 \fi
}%
\providecommand \natexlab [1]{#1}%
\providecommand \enquote  [1]{``#1''}%
\providecommand \bibnamefont  [1]{#1}%
\providecommand \bibfnamefont [1]{#1}%
\providecommand \citenamefont [1]{#1}%
\providecommand \href@noop [0]{\@secondoftwo}%
\providecommand \href [0]{\begingroup \@sanitize@url \@href}%
\providecommand \@href[1]{\@@startlink{#1}\@@href}%
\providecommand \@@href[1]{\endgroup#1\@@endlink}%
\providecommand \@sanitize@url [0]{\catcode `\\12\catcode `\$12\catcode
  `\&12\catcode `\#12\catcode `\^12\catcode `\_12\catcode `\%12\relax}%
\providecommand \@@startlink[1]{}%
\providecommand \@@endlink[0]{}%
\providecommand \url  [0]{\begingroup\@sanitize@url \@url }%
\providecommand \@url [1]{\endgroup\@href {#1}{\urlprefix }}%
\providecommand \urlprefix  [0]{URL }%
\providecommand \Eprint [0]{\href }%
\providecommand \doibase [0]{https://doi.org/}%
\providecommand \selectlanguage [0]{\@gobble}%
\providecommand \bibinfo  [0]{\@secondoftwo}%
\providecommand \bibfield  [0]{\@secondoftwo}%
\providecommand \translation [1]{[#1]}%
\providecommand \BibitemOpen [0]{}%
\providecommand \bibitemStop [0]{}%
\providecommand \bibitemNoStop [0]{.\EOS\space}%
\providecommand \EOS [0]{\spacefactor3000\relax}%
\providecommand \BibitemShut  [1]{\csname bibitem#1\endcsname}%
\let\auto@bib@innerbib\@empty
\bibitem [{\citenamefont {Elfwing}\ \emph {et~al.}(2018)\citenamefont
  {Elfwing}, \citenamefont {Uchibe},\ and\ \citenamefont {Doya}}]{SILU}%
  \BibitemOpen
  \bibfield  {author} {\bibinfo {author} {\bibfnamefont {S.}~\bibnamefont
  {Elfwing}}, \bibinfo {author} {\bibfnamefont {E.}~\bibnamefont {Uchibe}},\
  and\ \bibinfo {author} {\bibfnamefont {K.}~\bibnamefont {Doya}},\ }\bibfield
  {title} {\bibinfo {title} {Sigmoid-weighted linear units for neural network
  function approximation in reinforcement learning},\ }\href@noop {} {\bibfield
   {journal} {\bibinfo  {journal} {Neural networks}\ }\textbf {\bibinfo
  {volume} {107}},\ \bibinfo {pages} {3} (\bibinfo {year} {2018})}\BibitemShut
  {NoStop}%
\bibitem [{\citenamefont {Defazio}\ \emph {et~al.}(2024)\citenamefont
  {Defazio}, \citenamefont {Yang}, \citenamefont {Mehta}, \citenamefont
  {Mishchenko}, \citenamefont {Khaled},\ and\ \citenamefont
  {Cutkosky}}]{ScheduleFree}%
  \BibitemOpen
  \bibfield  {author} {\bibinfo {author} {\bibfnamefont {A.}~\bibnamefont
  {Defazio}}, \bibinfo {author} {\bibfnamefont {X.~A.}\ \bibnamefont {Yang}},
  \bibinfo {author} {\bibfnamefont {H.}~\bibnamefont {Mehta}}, \bibinfo
  {author} {\bibfnamefont {K.}~\bibnamefont {Mishchenko}}, \bibinfo {author}
  {\bibfnamefont {A.}~\bibnamefont {Khaled}},\ and\ \bibinfo {author}
  {\bibfnamefont {A.}~\bibnamefont {Cutkosky}},\ }\href
  {https://doi.org/10.48550/arXiv.2405.15682} {\bibinfo {title} {{The Road Less
  Scheduled}}} (\bibinfo {year} {2024}),\ \Eprint
  {https://arxiv.org/abs/2405.15682} {arXiv:2405.15682 [cs.LG]} \BibitemShut
  {NoStop}%
\end{thebibliography}%
